\documentclass[runningheads]{llncs}
\usepackage[T1]{fontenc}
\usepackage{newtxtext}
\usepackage[varvw]{newtxmath}
\usepackage{graphicx}
\usepackage{booktabs}
\usepackage{xcolor}
\usepackage{amsmath}
\usepackage{url}
\newif\ifinterim
\interimfalse
\newcommand{\resultstatus}{adapt-F0 240/240, fm-tabpfn 98/98, main-F0 112/112, main-F0-L1 112/112, main-FH 126/126, main-FH3 140/140, rolling-F0 336/336 (aggregated 2026-10-21T10:08:11+09:00)}

\newcommand{\nCells}{1,164}
\newcommand{\nRuns}{4,972}

\newcommand{\sigTrees}{56}
\newcommand{\sigNNlo}{78}
\newcommand{\sigNNhi}{89}

\newcommand{\lOneTreesSig}{94}
\newcommand{\rhoLocalLo}{0.10}
\newcommand{\rhoLocalHi}{0.43}
\newcommand{\rhoTransferLo}{0.01}
\newcommand{\rhoTransferHi}{0.21}
\newcommand{\maeSeen}{11.77}
\newcommand{\maeUnseen}{17.10}
\newcommand{\maeSeenMedian}{12.37}
\newcommand{\maeUnseenMedian}{17.70}
\newcommand{\shareSeen}{84}
\newcommand{\tabpfnWinsFzero}{14}
\newcommand{\nCellsPerView}{18}

\newcommand{\tabpfnMeanWorseCells}{14}

\newcommand{\tabmMeanRankFzero}{3.94}

\newcommand{\bestTreeMeanRankFzero}{6.28}
\newcommand{\tabpfnVsLOneWins}{15}
\newcommand{\tabpfnVsLOneN}{18}
\newcommand{\tabpfnVsLOneMargin}{0.19}

\newcommand{\pooledDeltaKR}{+0.64}

\newcommand{\pooledDeltaUS}{+0.40}
\newcommand{\pooledBetterShareJP}{71}
\newcommand{\pooledDeltaJP}{-0.38}
\newcommand{\gainFHcetr}{1.15}
\newcommand{\gainFHgetr}{1.09}

\newcommand{\gainFHthreeCetr}{0.19}
\newcommand{\gainFHthreeGetr}{0.30}
\newcommand{\shareFHthreeImproved}{91}
\newcommand{\gainFHtransferGetr}{1.94}
\newcommand{\gainFHlocalGetr}{0.51}
\newcommand{\adaptGapZeroCETR}{1.86}
\newcommand{\adaptGapOneCETR}{1.73}
\newcommand{\adaptGapQuarterCETR}{0.55}
\newcommand{\adaptGapFullCETR}{0.07}
\newcommand{\adaptGapZeroGETR}{3.44}
\newcommand{\adaptGapOneGETR}{3.33}
\newcommand{\adaptGapQuarterGETR}{1.40}
\newcommand{\adaptGapFullGETR}{0.57}
\newcommand{\adaptReachLocalFull}{26}

\newcommand{\lOneGainLoCETR}{0.60}
\newcommand{\lOneGainHiCETR}{1.02}
\newcommand{\lOneGainLoGETR}{0.17}
\newcommand{\lOneGainHiGETR}{0.71}
\newcommand{\lOneShareImproved}{86}

\newcommand{\rollingTopThree}{FT-Transformer, RealMLP and TabM}

\newcommand{\tabpfnLatencyS}{1.8}
\newcommand{\otherLatencyLo}{4}
\newcommand{\otherLatencyHi}{15}
\newcommand{\tabpfnSizeMB}{222}
\newcommand{\tabpfnFitS}{0.4}
\newcommand{\bestObservedRelMedianLocalFzeroCETR}{10}

\newcommand{\bestObservedRelMedianLocalFHCETR}{14}
\newcommand{\bestObservedRelMedianLocalFHGETR}{13}

\newcommand{\tabpfnMedianRankYearA}{1.33}
\newcommand{\tabpfnMedianRankYearB}{2.00}

\newcommand{\lossKRLightSquaredDiff}{0.94}
\newcommand{\lossKRLightSquaredLo}{0.62}
\newcommand{\lossKRLightSquaredHi}{1.27}
\newcommand{\treeNeuralGapSquared}{0.72}
\newcommand{\lossKRLightAbsoluteDiff}{-1.08}
\newcommand{\lossKRLightAbsoluteLo}{-1.36}
\newcommand{\lossKRLightAbsoluteHi}{-0.78}
\newcommand{\treeNeuralGapAbsolute}{0.41}
\newcommand{\historyKRCETRPersist}{22.25}
\newcommand{\historyKRCETRThreeYear}{18.39}
\newcommand{\historyKRCETRMedian}{15.74}
\newcommand{\historyKRCETRFzero}{16.00}
\newcommand{\historyKRCETRFH}{14.99}
\newcommand{\calibrationGETRKRA}{4.36}
\newcommand{\calibrationGETRKRB}{3.10}
\newcommand{\calibrationGETRUSA}{2.21}
\newcommand{\calibrationGETRUSB}{2.04}
\newcommand{\calibrationGETRJPA}{3.16}
\newcommand{\calibrationGETRJPB}{3.07}
\newcommand{\adaptQuarterCETRKR}{+1.11}
\newcommand{\adaptQuarterCETRUS}{+1.14}
\newcommand{\adaptQuarterCETRJP}{-0.60}

\newif\iffindingsverified
\findingsverifiedtrue
\iffindingsverified
  \newcommand{\finding}[1]{#1}
\else
  \newcommand{\finding}[1]{{\color{blue}#1}}
\fi
\ifinterim
  
\else
  
\fi

\begin{document}
\title{TriTaP-Bench: Loss Alignment and Cross-Country Generalisation in Effective Tax Rate Forecasting}
\titlerunning{TriTaP-Bench}
\author{Wonho Song\inst{1,\dagger} \and
Sejin Myung\inst{2,\dagger} \and
Hyungjoon Kim\inst{2,*}}
\authorrunning{W. Song, S. Myung, and H. Kim}
\institute{Electronics and Telecommunications Research Institute
\and Department of Computer Engineering, Changwon National University,\\
Changwon-si, Republic of Korea}
\maketitle
\begingroup
\renewcommand{\thefootnote}{\ensuremath{*}}
\footnotetext[1]{Corresponding author: Hyungjoon Kim. Email: \email{hyungjoon@changwon.ac.kr}.}
\renewcommand{\thefootnote}{\ensuremath{\dagger}}
\footnotetext[2]{Wonho Song and Sejin Myung contributed equally to this work.}
\endgroup

\ifinterim
\begin{center}\fbox{\parbox{0.95\textwidth}{\centering\footnotesize\color{red}
INTERIM DRAFT --- results not frozen: \resultstatus}}\end{center}
\else\iffindingsverified\else
\begin{center}\fbox{\parbox{0.95\textwidth}{\centering\footnotesize\color{blue}
Results frozen (\resultstatus). Blue interpretations await verification.}}\end{center}
\fi\fi

\begin{abstract}
TriTaP-Bench examines how training loss and country affect model selection for next-year effective
tax rate (ETR) forecasting. We compare seven tuned models and TabPFN, a tabular foundation model, with simple baselines using
Korean, US and Japanese listed firms. Fixed temporal splits support local, pooled and transfer
evaluation, alongside comparisons of historical inputs and target-country training data.
Transfer models are selected using source-country validation data. With financial ratios alone,
absolute-error training improves \lOneShareImproved\% of model--evaluation cells. For boosted trees,
the share of cells improving on the training-median baseline rises from \sigTrees\% to
\lOneTreesSig\%. TabPFN's median prediction achieves lower mean absolute error (MAE) than the best absolute-error-tuned
model in \tabpfnVsLOneWins{} of \tabpfnVsLOneN{} cells. Across the seven tuned models, one year of ETR history reduces MAE by
\gainFHcetr{} and \gainFHgetr{} ETR percentage points for cash and GAAP ETR, respectively.
Pooled training reduces average MAE in Japan and raises it in Korea and the US. Together, the
comparisons identify when training-loss alignment revises the apparent disadvantage of a model
and provide country-specific error estimates for model reuse.
\end{abstract}

\section{Introduction}
Effective tax rates (ETRs) relate taxes paid or reported to pre-tax income and are widely used in
corporate tax research~\cite{R05,R06,R24}. Analysts use management ETR guidance in earnings
forecasts~\cite{bratten2017}, and machine learning has been used to predict ETRs from tax
disclosures~\cite{R03}. An analyst choosing a forecasting model needs to know whether its measured
advantage carries over to the country and information available for the intended forecast.

The training loss is one source of variation in this comparison. A model fitted with squared error
is optimised for a different objective from mean absolute error (MAE), the metric used here.
Country coverage creates a second source of variation because firms operate under different tax
and accounting systems~\cite{R07}. Historical ETRs can also enter a forecast as model inputs or as a
simple prediction based on the previous year. These choices motivate comparisons under temporal
splits~\cite{R09} and geographic transfer~\cite{R11}, with training and evaluation information
kept separate~\cite{R12}.

Using the existing TriTaP panel of Korean (KR), US and Japanese (JP) listed firms~\cite{R01}, we
study next-year cash ETR (CETR) and GAAP ETR (GETR) forecasting. \textbf{RQ1} asks how aligning the
training loss with MAE changes the comparison between model families. \textbf{RQ2} asks how pooled
and transfer models compare with models trained in the evaluation country. \textbf{RQ3} asks how
historical ETR inputs and labelled target-country training firms change forecast error.

TriTaP-Bench contributes a comparison design that separates retraining for a different loss from
adding information about the target country. Loss comparisons share temporal splits and tuning caps.
Transfer models are selected using source-country validation data, while historical inputs,
historical-level calibration and local-data adaptation are evaluated separately. The resulting
comparisons support specific choices about candidate fitting and country reuse
(Section~\ref{sec:use}). Code, protocols and predictions will be made publicly available after the
review process.

\section{Related Work}
\textbf{Tax measurement and prediction.} Hanlon and Heitzman~\cite{R05} review tax proxies, and
Dyreng et al.~\cite{R06} motivate long-run measures. Henry and Sansing~\cite{R08} discuss truncation
and loss firms. Markle and Shackelford~\cite{R07} document country differences.
Guenther et al.~\cite{R03} examine ETR prediction with machine learning.
KoTaP~\cite{R02} and TriTaP~\cite{R01} supply the underlying panels. Earlier Korean-panel work
proposes a forecasting architecture and evaluates 2024 targets~\cite{R21}. Our study uses these forecasting tasks to
compare training objectives and cross-country transfer.

\textbf{Tabular evaluation.} Boosted trees~\cite{R14,R15,R16} provide strong tabular
baselines~\cite{R22}. Comparisons now include tabular neural networks such as
FT-Transformer~\cite{R17}, TabM~\cite{R18} and RealMLP~\cite{R19}, alongside foundation
models~\cite{R25,R20}. TabArena~\cite{R10} supports broad model evaluation.
TabReD~\cite{R09} examines temporal evaluation, WILDS~\cite{R11} studies distribution shift,
and Kapoor and Narayanan~\cite{R12} document leakage. TriTaP-Bench combines loss comparisons
with temporal and country splits for ETR forecasting, then measures how historical and local
training data change the transfer results.

\section{Problem Setting and Intended Use}
We use the published TriTaP targets~\cite{R01}. CETR measures cash taxes relative to pre-tax income,
and GETR measures reported tax expense relative to pre-tax income. The supplied targets lie in $[0,1]$.
A forecast pair links firm $i$'s fiscal year $t$ inputs to its year $t+1$ target when both firm-years
exist and the target is observed. Target years 2018--2021 form training, 2022 validation and
2023--2024 testing. This interval covers all three countries because complete Japanese coverage
begins in FY2017, the first input year, and the Korean panel ends in FY2024. There are 58,503
target-specific pairs from 30,167 distinct firm-year pairs (Table~\ref{tab:sample}). Rows with
missing inputs are retained.
\begin{table}[tb]
\centering
\scriptsize
\caption{Forecast pairs (firms): training 2018--2021, validation 2022, test 2023--2024 (target years).}
\label{tab:sample}
\begin{tabular}{llrrr}
\toprule
Country & Target & Train & Validation & Test \\
\midrule
KR & CETR & 3,058 (1,060) & 879 (879) & 1,833 (1,023) \\
KR & GETR & 3,058 (1,060) & 879 (879) & 1,833 (1,023) \\
US & CETR & 4,554 (1,540) & 1,303 (1,303) & 2,665 (1,530) \\
US & GETR & 4,393 (1,561) & 1,313 (1,313) & 2,598 (1,542) \\
JP & CETR & 8,267 (2,476) & 2,231 (2,231) & 4,668 (2,525) \\
JP & GETR & 8,181 (2,461) & 2,190 (2,190) & 4,600 (2,499) \\
\bottomrule
\end{tabular}
\end{table}

\textbf{Input sets.} F0 contains 14 financial ratios covering profitability, leverage, asset
composition, cash flow and growth. FH adds CETR and GETR from input year $t$. FH3 also adds their
values from $t-1$ and $t-2$. The protocol lists all inputs and excludes future-year variables and
residual-based tax proxies estimated over the full sample. Identifiers and country-specific
variables, including local-currency size, unharmonised industry codes and market ratios, are
excluded from every input set. Missing inputs receive indicators and training-median imputation.

\textbf{Intended use.}\label{sec:scope} The benchmark addresses analysts and corporate tax-analysis
teams comparing models for next-year consolidated ETR forecasts across markets. An ETR forecast
can serve as an input to earnings or cash-tax analysis alongside a pre-tax income forecast.
We evaluate the ETR component using a fixed data snapshot and chronological target-year splits.

For target $y_{i,t+1}$ and input set $x_{i,t}^{(h)}$, a model produces
$\hat y_{i,t+1}=f(x_{i,t}^{(h)})$. Each country--setting test set $E$ is evaluated by
\[
 \operatorname{MAE}_{E}(f)=\frac{1}{|E|}\sum_{(i,t)\in E}
       |y_{i,t+1}-f(x_{i,t}^{(h)})|.
\]
We report MAE$\times100$ in ETR percentage points, abbreviated as points below.

\section{Experimental Design}
\subsection{Loss alignment and model comparison (RQ1)}
The seven tuned models comprise Elastic Net~\cite{R23}, the boosted trees
XGBoost~\cite{R14}, LightGBM~\cite{R15} and CatBoost~\cite{R16}, and three tabular neural networks.
The neural networks are RealMLP~\cite{R19}, TabM with numerical
embeddings~\cite{R18,gorishniy2022embeddings}, and FT-Transformer~\cite{R17}.
The main runs use default squared-error losses. We repeat the comparisons with absolute-error
training using the same splits, tuning caps and seeds. The trees and neural networks switch losses.
The linear model changes from Elastic Net to $\ell_1$-penalised median regression.

TabPFN uses the v3 regression checkpoint with package version 8.5.0. Its filename and SHA256 are
recorded in the protocol. References~\cite{R25,R20} describe the model family and this generation.
The checkpoint was pretrained exclusively on synthetic data~\cite{R20}.
All labelled training rows in a cell serve as context, up to 15,879 rows in the pooled setting.
We use library defaults without hyperparameter tuning or subsampling. The context contains training rows only.
TabPFN provides mean and median predictions from the same model. The median minimises expected
absolute error under its predicted distribution, motivating the comparison with its mean prediction.

\subsection{Local, pooled and transfer settings (RQ2)}
Local models are trained and selected in one country. Pooled models use all three countries for
training and selection, and are evaluated in each country. Transfer models are trained and selected
in two source countries and evaluated in the third, the target country. These seven training
settings yield nine country--setting evaluation cells per target.

In transfer runs, preprocessing, early stopping and hyperparameter selection use source-country
data only. FH and FH3 provide the evaluated firms' historical ETRs as prediction inputs in every
setting.

\subsection{Historical ETRs and local-data adaptation (RQ3)}
Models using FH and FH3 are tuned separately under the same protocol as F0.
The training-median baseline predicts the median training target in each setting.
The persistence baseline predicts the input-year target, and the three-year-mean baseline predicts
its average over three historical years. Missing lagged targets are replaced by the training median
for that setting.

Historical-level calibration adjusts F0 transfer predictions using the target country's historical
ETR level. For country $c$ and forecast year $u$, the adjustment is
\[
 \delta_{c,u}=\operatorname{median}_{i\in E_{c,u}} y_{i,u-1}
             -\operatorname{median}_{j\in S} y_j.
\]
Here $E_{c,u}$ denotes the evaluated country-year cohort, $y_{i,u-1}$ its observed input-year target,
and $S$ the source training set. We add $\delta_{c,u}$ to each F0 transfer prediction and clip it to
$[0,1]$. The adjustment is calculated separately for each forecast year using that cohort's
observed lagged targets.

Local-data adaptation adds 1, 5, 10, 25 or 100\% of target-country training firms and their
training-year rows to the source training data. A fixed permutation with seed 2027 defines nested
subsets. The source-selected hyperparameters and source-country validation set remain fixed.
Each subset is fitted with five seeds. This analysis covers the seven tuned models.

\subsection{Shared evaluation protocol}
Preprocessing is fitted on training rows. After median imputation and missing indicators,
TabM and FT-Transformer use quantile normalisation. Elastic Net uses clipping and standardisation,
while RealMLP applies robust scaling. Duplicate or constant transformed columns are removed
using training data, and predictions are clipped to $[0,1]$.

Each model--target--setting--input-set cell receives a cap of 100 Optuna TPE
trials~\cite{akiba2019optuna} or 60 minutes, whichever stops new trials first.
Hyperparameter selection minimises validation MAE averaged equally over source countries.
Early stopping uses row-level validation MAE. Selected configurations are refitted on the training
rows with five seeds, keeping validation rows separate.

Reported MAE averages seed-specific errors. Saved outputs also contain RMSE, $R^2$ and Spearman
correlation. Firm-cluster paired bootstrap intervals use 2,000 resamples of seed-averaged row errors.
Table stars mark lower error than the training-median baseline when the unadjusted 95\% interval
for their difference lies below zero. We also compare each pooled model with its local counterpart
on the same test firms. Where we report the best model in a group, we use the lowest
test MAE among the stated models.

Rolling evaluation tests 2022, 2023 and 2024 with library defaults for the seven tuned models.
Runs execute sequentially within the benchmark on an Intel Core Ultra 9 285K workstation with
64\,GB RAM and an RTX 5080 16\,GB GPU. Trees use eight CPU threads, and neural networks use the GPU.
The logs record search and fit times along with prediction latency, memory and model size.
The completed study contains \nCells{} cells and \nRuns{} successful fits. The absolute-error,
FH3 and TabPFN analyses were added after the initial results were examined.

\section{Results}
\subsection{Absolute-error training improves boosted-tree comparisons (RQ1)}
\begin{table}[tb]
\centering
\scriptsize
\setlength{\tabcolsep}{3.2pt}
\caption{F0 test MAE$\times$100 (2023--2024), averaged over five seeds. Bold: column minimum. $^{\ast}$: lower error than the training-median baseline (unadjusted 95\% paired firm-bootstrap interval).}
\label{tab:main}
\begin{tabular}{lccccccccc}
\toprule
 & \multicolumn{3}{c}{Local} & \multicolumn{3}{c}{Pooled} & \multicolumn{3}{c}{Transfer} \\
\cmidrule(lr){2-4}\cmidrule(lr){5-7}\cmidrule(lr){8-10}
Model & KR & US & JP & KR & US & JP & KR & US & JP \\
\midrule
\multicolumn{10}{l}{\textit{CETR}} \\
Train median & 15.74 & 16.63 & 14.70 & 17.62 & 15.91 & 14.93 & 18.23 & \textbf{16.51} & 17.48 \\
Elastic Net & 16.78 & 15.58$^{\ast}$ & 16.00 & 17.87 & 16.36 & 14.90 & 18.93 & 19.66 & 15.22$^{\ast}$ \\
XGBoost & 16.60 & 15.49$^{\ast}$ & 15.76 & 16.91$^{\ast}$ & 15.88 & 15.15 & 18.71 & 18.73 & 15.47$^{\ast}$ \\
LightGBM & 16.68 & 15.52$^{\ast}$ & 15.77 & 16.78$^{\ast}$ & 15.79 & 15.09 & 18.42 & 18.64 & 15.25$^{\ast}$ \\
CatBoost & 16.57 & 15.59$^{\ast}$ & 15.84 & 16.94$^{\ast}$ & 15.80 & 15.20 & 18.74 & 18.89 & 15.53$^{\ast}$ \\
RealMLP & 14.80$^{\ast}$ & 15.60$^{\ast}$ & 14.42$^{\ast}$ & 15.21$^{\ast}$ & 15.62$^{\ast}$ & 14.47$^{\ast}$ & 18.29 & 17.48 & 16.27$^{\ast}$ \\
TabM & 15.35$^{\ast}$ & 15.38$^{\ast}$ & 15.00 & 15.13$^{\ast}$ & 15.44$^{\ast}$ & 14.48$^{\ast}$ & 17.10$^{\ast}$ & 18.42 & 15.86$^{\ast}$ \\
FT-Transformer & 15.24$^{\ast}$ & 15.53$^{\ast}$ & 14.81 & 14.78$^{\ast}$ & 15.83 & 14.20$^{\ast}$ & 17.58$^{\ast}$ & 18.05 & 16.07$^{\ast}$ \\
TabPFN (mean) & 14.90$^{\ast}$ & \textbf{14.95}$^{\ast}$ & 15.17 & 15.21$^{\ast}$ & \textbf{15.15}$^{\ast}$ & 14.78 & 16.55$^{\ast}$ & 18.85 & \textbf{14.44}$^{\ast}$ \\
TabPFN (median) & \textbf{13.62}$^{\ast}$ & 15.44$^{\ast}$ & \textbf{13.69}$^{\ast}$ & \textbf{13.82}$^{\ast}$ & 15.36$^{\ast}$ & \textbf{13.61}$^{\ast}$ & \textbf{14.90}$^{\ast}$ & 17.37 & 15.64$^{\ast}$ \\
\midrule
\multicolumn{10}{l}{\textit{GETR}} \\
Train median & 9.52 & 10.02 & 8.38 & 13.36 & 11.34 & 9.13 & 14.96 & 12.96 & 12.97 \\
Elastic Net & 9.44$^{\ast}$ & 9.96 & 8.94 & 11.30$^{\ast}$ & 10.98$^{\ast}$ & 8.41$^{\ast}$ & 13.70$^{\ast}$ & 15.90 & 11.88$^{\ast}$ \\
XGBoost & 9.30$^{\ast}$ & 9.71$^{\ast}$ & 8.75 & 10.34$^{\ast}$ & 10.25$^{\ast}$ & 8.37$^{\ast}$ & 13.87$^{\ast}$ & 12.95 & 11.57$^{\ast}$ \\
LightGBM & 9.27$^{\ast}$ & 9.69$^{\ast}$ & 8.76 & 10.22$^{\ast}$ & 10.25$^{\ast}$ & 8.41$^{\ast}$ & 13.83$^{\ast}$ & 12.89 & 11.57$^{\ast}$ \\
CatBoost & 9.31$^{\ast}$ & 9.75$^{\ast}$ & 8.76 & 10.23$^{\ast}$ & 10.32$^{\ast}$ & 8.51$^{\ast}$ & 13.70$^{\ast}$ & 13.39 & 11.71$^{\ast}$ \\
RealMLP & 8.83$^{\ast}$ & 9.76$^{\ast}$ & 8.28$^{\ast}$ & 9.67$^{\ast}$ & 10.04$^{\ast}$ & 8.36$^{\ast}$ & 12.87$^{\ast}$ & 11.41$^{\ast}$ & 12.25$^{\ast}$ \\
TabM & 9.03$^{\ast}$ & 9.68$^{\ast}$ & 8.33 & 9.82$^{\ast}$ & 10.04$^{\ast}$ & 8.36$^{\ast}$ & 12.22$^{\ast}$ & 11.99$^{\ast}$ & 11.32$^{\ast}$ \\
FT-Transformer & 8.90$^{\ast}$ & 9.91$^{\ast}$ & 8.36 & 9.82$^{\ast}$ & 10.17$^{\ast}$ & 8.53$^{\ast}$ & 11.97$^{\ast}$ & 12.29$^{\ast}$ & 11.73$^{\ast}$ \\
TabPFN (mean) & 8.51$^{\ast}$ & 9.20$^{\ast}$ & 8.29 & 8.71$^{\ast}$ & 9.20$^{\ast}$ & 8.15$^{\ast}$ & 11.22$^{\ast}$ & 11.64$^{\ast}$ & \textbf{9.54}$^{\ast}$ \\
TabPFN (median) & \textbf{8.27}$^{\ast}$ & \textbf{9.19}$^{\ast}$ & \textbf{7.74}$^{\ast}$ & \textbf{8.39}$^{\ast}$ & \textbf{8.96}$^{\ast}$ & \textbf{7.79}$^{\ast}$ & \textbf{10.26}$^{\ast}$ & \textbf{10.96}$^{\ast}$ & 11.05$^{\ast}$ \\
\bottomrule
\end{tabular}
\end{table}

\finding{With F0 inputs, the squared-error comparison favours neural models over boosted trees
(Table~\ref{tab:main}). Under the bootstrap comparison, the share of cells improving on the
training-median baseline is \sigTrees\% on average for boosted trees and \sigNNlo--\sigNNhi\%
for neural models. TabM has the best mean rank among tuned models (\tabmMeanRankFzero), ahead of
the best boosted tree (\bestTreeMeanRankFzero). For local Japanese CETR, none of the boosted trees
improves significantly on the training-median baseline. For CETR transfer to the US, this also
holds for all evaluated models.}

\begin{table}[tb]
\centering
\scriptsize
\setlength{\tabcolsep}{3.5pt}
\caption{F0 loss alignment: squared ($\ell_2$) versus absolute ($\ell_1$) error training. MAE$\times$100 averages nine cells per target. $\Delta=\ell_1-\ell_2$. $<$med: percentage of $\ell_1$ cells improving on the training-median baseline (95\% bootstrap interval).}
\label{tab:loss}
\begin{tabular}{lrrrrrrrr}
\toprule
 & \multicolumn{4}{c}{CETR} & \multicolumn{4}{c}{GETR} \\
\cmidrule(lr){2-5}\cmidrule(lr){6-9}
Model & $\ell_2$ & $\ell_1$ & $\Delta$ & $<$med & $\ell_2$ & $\ell_1$ & $\Delta$ & $<$med \\
\midrule
Linear (EN $\to$ LAD) & 16.81 & 16.05 & -0.76 & 67\% & 11.17 & 10.99 & -0.17 & 78\% \\
XGBoost & 16.52 & 15.53 & -0.99 & 89\% & 10.57 & 10.06 & -0.51 & 100\% \\
LightGBM & 16.44 & 15.42 & -1.02 & 89\% & 10.54 & 10.04 & -0.50 & 100\% \\
CatBoost & 16.57 & 15.63 & -0.94 & 89\% & 10.63 & 10.08 & -0.55 & 100\% \\
RealMLP & 15.80 & 15.09 & -0.70 & 89\% & 10.16 & 9.45 & -0.71 & 100\% \\
TabM & 15.79 & 15.06 & -0.73 & 89\% & 10.09 & 9.59 & -0.50 & 100\% \\
FT-Transformer & 15.79 & 15.19 & -0.60 & 89\% & 10.19 & 9.73 & -0.46 & 100\% \\
\bottomrule
\end{tabular}
\end{table}

\finding{The absolute-error reruns test this comparison with training aligned to the reported
metric (Table~\ref{tab:loss}). They improve \lOneShareImproved\% of model--evaluation cells.
Average MAE reductions by model range from \lOneGainLoCETR{} to
\lOneGainHiCETR{} points for CETR and \lOneGainLoGETR{} to \lOneGainHiGETR{} for GETR.
For boosted trees, the share of cells improving on the training-median baseline reaches
\lOneTreesSig\%.}

\finding{This change reverses the baseline comparison for local CETR in Korea and Japan.
All three boosted trees move from higher to lower
error than the training-median baseline, with paired intervals on opposite sides of zero.
For Korean LightGBM, the difference changes from $+\lossKRLightSquaredDiff$ points
(95\% interval $[\lossKRLightSquaredLo,\lossKRLightSquaredHi]$) to
$\lossKRLightAbsoluteDiff$ ($[\lossKRLightAbsoluteLo,\lossKRLightAbsoluteHi]$).
Across the nine CETR cells, the mean MAE gap between boosted trees and neural models
narrows from \treeNeuralGapSquared{} to \treeNeuralGapAbsolute{} points.}

\finding{TabPFN's advantage persists against the refitted candidates. Its median prediction has
the lowest model MAE in \tabpfnWinsFzero{} of \nCellsPerView{} F0 squared-error comparison cells
and beats the best absolute-error-tuned model in \tabpfnVsLOneWins{} of \tabpfnVsLOneN{} cells,
with an average difference of \tabpfnVsLOneMargin{} points. The choice of prediction also matters
within TabPFN: its median prediction outperforms its mean prediction in \tabpfnMeanWorseCells{}
cells. The mean is more accurate for local and pooled US CETR and for both targets transferred
to Japan. Both the fitting loss and the point prediction affect the MAE comparison.}

\subsection{Country-specific effects of pooling and transfer (RQ2)}
\begin{table}[tb]
\centering
\scriptsize
\setlength{\tabcolsep}{5pt}
\caption{F0 pooling versus local training. MAE$\times$100 averages seven tuned models. Lower/higher: model counts with a negative/positive unadjusted 95\% paired firm-bootstrap interval for pooled minus local MAE.}
\label{tab:pooling}
\begin{tabular}{llrrrrr}
\toprule
Target & Country & Local & Pooled & $\Delta$ & Lower & Higher \\
\midrule
CETR & KR & 16.00 & 16.23 & +0.23 & 2/7 & 4/7 \\
CETR & US & 15.53 & 15.82 & +0.29 & 0/7 & 5/7 \\
CETR & JP & 15.37 & 14.79 & -0.58 & 6/7 & 0/7 \\
\midrule
GETR & KR & 9.15 & 10.20 & +1.05 & 0/7 & 7/7 \\
GETR & US & 9.78 & 10.29 & +0.51 & 0/7 & 7/7 \\
GETR & JP & 8.60 & 8.42 & -0.18 & 4/7 & 1/7 \\
\bottomrule
\end{tabular}
\end{table}

\finding{The benefit of pooling is concentrated in Japan (Table~\ref{tab:pooling}). It reduces
error in \pooledBetterShareJP\% of Japanese tuned-model--target
cells, with a mean MAE change of \pooledDeltaJP{} points. The corresponding mean changes are
\pooledDeltaKR{} in Korea and \pooledDeltaUS{} in the US.
The paired comparisons show how consistently the models follow this country pattern. For GETR, all seven models have higher
pooled error in Korea and the US, with paired intervals above zero. In Japan, six of seven CETR
comparisons and four of seven GETR comparisons have intervals below zero.}

\begin{table}[tb]
\centering
\scriptsize
\setlength{\tabcolsep}{3.5pt}
\caption{F0 transfer with year-specific historical-level calibration (+calibration). MAE$\times$100 over 2023--2024 and five seeds. Calibration uses target-country lagged ETRs.}
\label{tab:transfer}
\begin{tabular}{llrrrrrr}
\toprule
 & & \multicolumn{3}{c}{Seven tuned models (mean)} & \multicolumn{3}{c}{TabPFN (median)} \\
\cmidrule(lr){3-5}\cmidrule(lr){6-8}
Target & Country & Local & Transfer & +calibration & Local & Transfer & +calibration \\
\midrule
CETR & KR & 16.00 & 18.25 & 15.77 & 13.62 & 14.90 & 15.31 \\
CETR & US & 15.53 & 18.55 & 17.11 & 15.44 & 17.37 & 18.03 \\
CETR & JP & 15.37 & 15.67 & 15.91 & 13.69 & 15.64 & 14.71 \\
GETR & KR & 9.15 & 13.17 & 9.44 & 8.27 & 10.26 & 9.99 \\
GETR & US & 9.78 & 12.98 & 10.85 & 9.19 & 10.96 & 10.31 \\
GETR & JP & 8.60 & 11.72 & 8.60 & 7.74 & 11.05 & 8.68 \\
\bottomrule
\end{tabular}
\end{table}

\finding{In the transfer setting, target-country firms are absent from training and model
selection. Mean MAE rises relative to local training in every country--target combination
for the seven tuned models
(Table~\ref{tab:transfer}). Their Spearman rank correlations under transfer
range from \rhoTransferLo{} to \rhoTransferHi, compared with \rhoLocalLo--\rhoLocalHi{} for
local models. This gap motivates the next comparison: how much error changes when historical
ETRs or labelled training firms from the target country are introduced.}

\subsection{Historical inputs and local-data adaptation reduce mean error (RQ3)}
\begin{table}[tb]
\centering
\scriptsize
\setlength{\tabcolsep}{3.5pt}
\caption{F0/FH/FH3: no/one/three years of ETR history. Country-averaged MAE$\times$100. Mean: seven-model average. Best: per-country minimum test MAE.}
\label{tab:history}
\begin{tabular}{llrrrrrrrrr}
\toprule
 & & \multicolumn{3}{c}{Baselines} & \multicolumn{3}{c}{Mean of tuned models} & \multicolumn{3}{c}{Best tuned model} \\
\cmidrule(lr){3-5}\cmidrule(lr){6-8}\cmidrule(lr){9-11}
Target & Setting & Median & Persist. & 3y mean & F0 & FH & FH3 & F0 & FH & FH3 \\
\midrule
CETR & Local & 15.69 & 19.44 & 16.99 & 15.63 & 14.66 & 14.52 & 14.87 & 14.17 & 13.99 \\
CETR & Pooled & 16.16 & 19.43 & 17.02 & 15.61 & 14.73 & 14.55 & 14.81 & 14.25 & 14.09 \\
CETR & Transfer & 17.41 & 19.45 & 17.04 & 17.49 & 15.88 & 15.62 & 16.60 & 15.23 & 15.03 \\
\midrule
GETR & Local & 9.31 & 9.65 & 9.54 & 9.18 & 8.66 & 8.51 & 8.93 & 8.42 & 8.31 \\
GETR & Pooled & 11.28 & 9.68 & 9.57 & 9.64 & 8.81 & 8.58 & 9.36 & 8.56 & 8.35 \\
GETR & Transfer & 13.63 & 9.75 & 9.60 & 12.62 & 10.68 & 10.16 & 11.57 & 9.84 & 9.37 \\
\bottomrule
\end{tabular}
\end{table}

\finding{Using historical ETRs as inputs (FH) improves all seven tuned models in every evaluation
cell, reducing MAE by an average of
\gainFHcetr{} points for CETR and \gainFHgetr{} for GETR (Table~\ref{tab:history}).
For GETR, the gain is larger under transfer (\gainFHtransferGetr{} points) than under local
training (\gainFHlocalGetr{}), linking the value of historical inputs to the country shift.
Extending the input history to FH3 improves \shareFHthreeImproved\% of cells,
with additional average reductions of \gainFHthreeCetr{} points for CETR and
\gainFHthreeGetr{} for GETR.}

\finding{Using history as an input yields a different comparison from carrying past values
forward. For local Korean CETR, adding one year of history reduces the tuned models' mean MAE
from \historyKRCETRFzero{} to \historyKRCETRFH{} on the same test firms. Persistence instead
has MAE \historyKRCETRPersist{} and the three-year-mean baseline \historyKRCETRThreeYear{},
both above \historyKRCETRMedian{} for the training-median baseline.
The comparison changes for GETR transfer to the US, where persistence achieves lower MAE than
the best FH model.}

\finding{Historical-level calibration uses the past ETR level to adjust F0 transfer predictions
without refitting (Table~\ref{tab:transfer}). GETR error falls in every country for both the
seven-model mean and TabPFN's median prediction. The tuned models' mean improvement also
appears within each test year. Across 2023 and 2024, reductions span
\calibrationGETRKRB--\calibrationGETRKRA{} points in Korea,
\calibrationGETRUSB--\calibrationGETRUSA{} in the US and
\calibrationGETRJPB--\calibrationGETRJPA{} in Japan.
CETR shows why this adjustment must be evaluated for the particular model: the tuned-model
mean improves in Korea and the US but worsens in Japan, whereas TabPFN's median prediction
improves in Japan and worsens in Korea and the US.}

\begin{figure}[tb]
\centering
\includegraphics[width=0.86\textwidth]{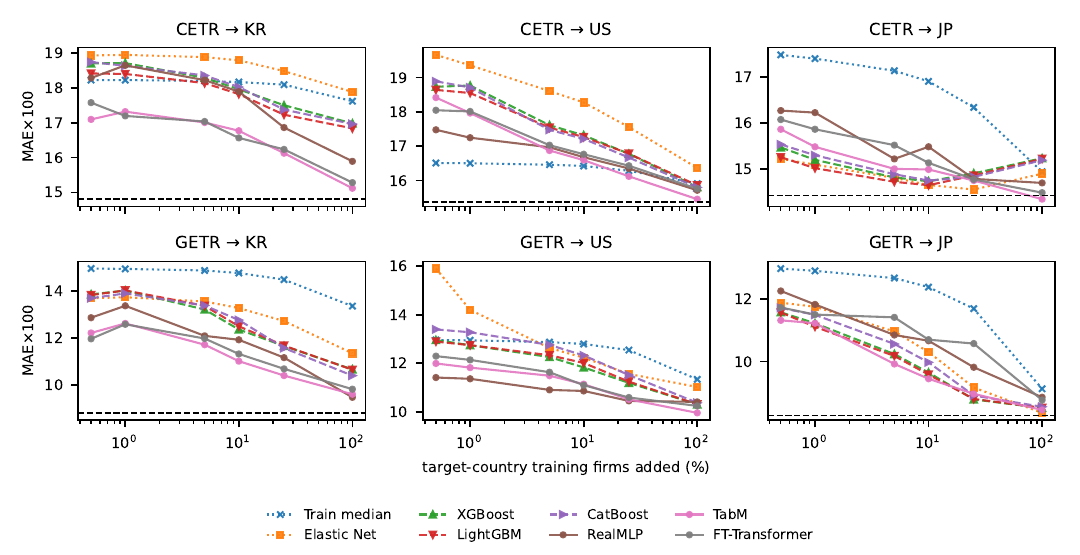}
\caption{Local-data adaptation (F0, seven tuned models and training-median baseline). Dashed line: lowest local test MAE among tuned models. Zero added firms shown at 0.5 on the log axis.}
\label{fig:adapt}
\end{figure}

\finding{Local-data adaptation reduces the average gap to local models by refitting with labelled
target-country firms (Fig.~\ref{fig:adapt}). From initial gaps of \adaptGapZeroCETR{} CETR and
\adaptGapZeroGETR{} GETR points, adding 1\% of firms brings the gaps to \adaptGapOneCETR{}
and \adaptGapOneGETR{}. With 25\%, they fall to \adaptGapQuarterCETR{} and
\adaptGapQuarterGETR{} points. At this fraction, mean CETR error is below the local-model mean
in Japan (gap \adaptQuarterCETRJP{}) but remains above it in Korea (\adaptQuarterCETRKR{})
and the US (\adaptQuarterCETRUS{}). Adding all target-country training firms reduces the overall
gaps further to \adaptGapFullCETR{} CETR and \adaptGapFullGETR{} GETR points.
At that size, \adaptReachLocalFull\% of model--evaluation cells reach or improve on the
corresponding local model.}

\subsection{Performance across years and prediction costs}
\finding{With library defaults, \rollingTopThree{} occupy the top three model ranks in every
rolling test year for both targets.
The main F0 experiment gives a complementary comparison with the fitted configurations held fixed:
TabPFN's median prediction ranks first
in both 2023 and 2024, with mean ranks of \tabpfnMedianRankYearA{} and
\tabpfnMedianRankYearB, respectively.}

\finding{Error also differs according to whether the test firm appears in the training data.
For local and pooled models, MAE is \maeUnseen{} on unseen firms
(those absent from training) and \maeSeen{} on seen firms (those observed during training). The latter account for
\shareSeen\% of test rows. The training-median baseline also has higher error on unseen firms
(\maeUnseenMedian{} versus \maeSeenMedian), showing that the difference also occurs in a
predictor that ignores firm features.}

\begin{table}[tb]
\centering
\scriptsize
\setlength{\tabcolsep}{3pt}
\caption{F0 costs averaged over 14 training cells. MAE ranks cover 18 evaluation cells including the training-median baseline. Lat.\,b1: median single-row prediction time, preprocessing included.}
\label{tab:cost}
\begin{tabular}{lrrrrrrr}
\toprule
Model & Rank & Search [s] & Trials & Fit [s] & GPU [MB] & Lat.\,b1 [ms] & Size [MB] \\
\midrule
Elastic Net & 8.39 & 76 & 100 & 0.61 & -- & 7.8 & 0.00 \\
XGBoost & 6.78 & 63 & 100 & 0.49 & -- & 3.6 & 2.34 \\
LightGBM & 6.28 & 66 & 100 & 0.63 & -- & 3.6 & 3.13 \\
CatBoost & 7.67 & 281 & 100 & 2.49 & -- & 4.3 & 1.90 \\
RealMLP & 4.56 & 2834 & 87 & 46.37 & 83 & 15.0 & 0.36 \\
TabM & 3.94 & 444 & 100 & 4.55 & 546 & 5.8 & 4.14 \\
FT-Transformer & 5.06 & 906 & 100 & 10.16 & 766 & 7.0 & 5.06 \\
TabPFN (mean) & 2.78 & -- & -- & 0.48 & 232 & 1837.2 & 222.48 \\
TabPFN (median) & 1.56 & -- & -- & 0.44 & 232 & 1811.3 & 222.48 \\
\bottomrule
\end{tabular}
\end{table}

\finding{TabPFN combines a short context-fitting call with a longer single-row prediction call
(Table~\ref{tab:cost}). Using its pretrained checkpoint without hyperparameter search, context
fitting takes \tabpfnFitS\,s on average. A single-row prediction takes about
\tabpfnLatencyS\,s, compared with \otherLatencyLo--\otherLatencyHi\,ms for the other models.
The shared checkpoint occupies \tabpfnSizeMB\,MB. These measurements describe the fitting and
prediction calls on the benchmark workstation.}

\section{Discussion}\label{sec:use}
\subsection{Implications for candidate comparison}
The results motivate separate choices about candidate fitting and training-country coverage.
The baseline reversals show why a boosted tree can merit reconsideration under an MAE objective
(Table~\ref{tab:loss}). The pooling comparisons show that adding countries has a different
consequence in Japan from Korea and the US (Table~\ref{tab:pooling}). A favourable model-family
comparison therefore does not by itself determine which countries should supply the training
rows. These are distinct decisions in constructing a forecast for a particular market.

The local test minima give a common scale for assessing the information added by ETR history.
Among all models, including both TabPFN predictions, the lowest local test MAE is about
\bestObservedRelMedianLocalFzeroCETR\% below the training-median baseline without ETR history.
With one year of history, the reduction is \bestObservedRelMedianLocalFHGETR--\bestObservedRelMedianLocalFHCETR\%.
These values average the relative reductions of country-specific test minima separately for each target.
They support evaluating access to historical inputs alongside a change in model family.

\subsection{Proposed use in ETR forecasting}
For the analyst setting in Section~\ref{sec:scope}, Table~\ref{tab:lessons} connects the findings
to candidate evaluation. A practitioner can compare candidates and baselines using validation MAE
under the intended input set, then evaluate the selected candidate on held-out data.
When a transferred model is being considered, target-country validation data can support a direct
comparison with a locally trained candidate. That design should be recorded separately from the
source-country selection used in the transfer experiments here.

\begin{table}[tb]
\centering\small
\setlength{\tabcolsep}{4pt}
\caption{Proposed evaluation steps grounded in the benchmark results.}
\label{tab:lessons}
\begin{tabular}{p{0.19\textwidth}p{0.34\textwidth}p{0.37\textwidth}}
\toprule
Decision & Evidence & Proposed evaluation \\
\midrule
Candidate fitting & Absolute-error training raises boosted-tree baseline improvements from \sigTrees\% to \lOneTreesSig\% of cells. & Fit the candidate for MAE and compare it with the training-median baseline on validation data. \\
Country reuse & Transfer gaps average \adaptGapZeroCETR{} CETR and \adaptGapZeroGETR{} GETR points before adaptation. & Compare transfer and local models in the intended country when local validation labels are available. \\
Historical inputs & FH reduces mean MAE by \gainFHcetr{} CETR and \gainFHgetr{} GETR points across tuned models. & Include historical ETRs as predictors and compare the resulting model with persistence on the same firms. \\
\bottomrule
\end{tabular}
\end{table}

The seen/unseen comparison supports reporting error separately for firms absent from training.
History availability can be checked in the same evaluation, including the treatment of missing
historical values. The measured single-row latency provides a starting point for assessing the
prediction workload required by the user's forecasting process.

\subsection{Limitations and scope}
The fixed snapshot contains fiscal-year values without publication or restatement timestamps.
The temporal splits therefore cannot reconstruct the disclosures available at each forecast date.
A point-in-time evaluation requires those timestamps or archived disclosure snapshots.

The evidence covers listed firms in three countries and two main test years. Country differences
combine economic and accounting variation with differences in measurement and preprocessing.
Broader applicability needs evaluation in additional markets and periods. The measured outcome
is ETR forecast error, so effects on tax-amount forecasts or analysts' decisions require a separate
study with task-specific outcomes.

\section{Conclusion}
In TriTaP-Bench, retraining for MAE changes the assessment of boosted trees for next-year ETR
forecasting. Their improved comparisons with the training-median baseline support reconsidering
a candidate before attributing its error to the model family. TabPFN's median prediction retains
an MAE advantage over the best absolute-error-tuned model in most F0 cells.

The usefulness of target-country information depends on how it enters the forecast. For the seven
tuned models, ETR history yields consistent gains when used as an input. Historical-level
calibration instead has effects that vary across models and countries. Local-data adaptation
also reduces the average gap to local models. These results give practitioners a basis for deciding
whether to obtain historical inputs or add target-country training firms when reusing a model.

The benchmark can guide which comparisons to carry into an analyst's evaluation, including
refitting a candidate and assessing the country coverage and historical inputs required by the
forecast. A subsequent point-in-time study can evaluate those candidates alongside the analyst's
existing forecasting process.

\bibliographystyle{splncs04}
\bibliography{references,extra}
\end{document}